\documentclass[sigconf,anonymous=false]{acmart}

\usepackage{graphicx} 
\usepackage{tabularx}
\usepackage{tikz}
\usepackage{tikzsymbols}
\usepackage{circledsteps}
\usepackage{array}
\usepackage{listings}
\lstdefinelanguage{json}{
    morestring=[b]",
    morecomment=[l]{//},
    morecomment=[s]{/*}{*/},
    morekeywords={true,false,null},
    sensitive=false,
}
\usepackage{xargs}

\usepackage[pdftex,dvipsnames]{xcolor} 
\usepackage[colorinlistoftodos,prependcaption,textsize=tiny]{todonotes}

\usepackage{paralist} 

\usepackage[utf8]{inputenc} 
\usepackage[T1]{fontenc}
\usepackage{hyperref}

\newcommandx{\valerie}[2][1=]{\todo[linecolor=red,backgroundcolor=red!25,bordercolor=red,#1]{#2}}
\newcommandx{\lina}[2][1=]{\todo[linecolor=teal,backgroundcolor=teal!25,bordercolor=teal,#1]{#2}}
\newcommandx{\meike}[2][1=]{\todo[linecolor=blue,backgroundcolor=blue!25,bordercolor=blue,#1]{#2}}
\newcommandx{\kevin}[2][1=]{\todo[linecolor=green,backgroundcolor=green!25,bordercolor=green,#1]{#2}}
\newcommandx{\myownnotes}[2][1=]{\todo[linecolor=red,backgroundcolor=orange!25,bordercolor=red,#1]{#2}}
\newcommandx{\meikelastcheck}[2][1=]{\todo[linecolor=blue,backgroundcolor=yellow!25,bordercolor=blue,#1]{#2}}

\title{Tell me about your data\\Data profiling with EDaM}
\author{Lina Razouk}
\orcid{0009-0002-0364-5595}
\affiliation{
  \institution{University of Regensburg}
  \department{Data Engineering Group}
  \city{Regensburg}
  \country{Germany}}
\email{lina.razouk@ur.de}

\author{Valerie Restat}
\orcid{0000-0002-5960-5886}
\affiliation{
  \institution{FernUniversität in Hagen}
  \department{Databases and Information Systems}
  \city{Hagen}
  \country{Germany}}
\email{valerie.restat@fernuni-hagen.de}

\author{Kevin Kramer} 
\orcid{0009-0003-7595-532X}
\affiliation{
  \institution{FernUniversität in Hagen}
  \department{Databases and Information Systems}
  \city{Hagen}
  \country{Germany}}
\email{kevin.kramer@fernuni-hagen.de}

\author{Uta Störl} 
\orcid{0000-0003-2771-142X}
\affiliation{
  \institution{FernUniversität in Hagen}
  \department{Databases and Information Systems}
  \city{Hagen}
  \country{Germany}}
\email{uta.stoerl@fernuni-hagen.de}

\author{Meike Klettke}
\orcid{0000-0003-0551-8389}
\affiliation{
  \institution{University of Regensburg}
  \department{Data Engineering Group}
  \city{Regensburg}
  \country{Germany}}
\email{meike.klettke@ur.de}
 
\begin{document}

\begin{abstract}
    Data profiles have been developed to provide an abstract overview of the characteristics of datasets.
 In our tool EDaM (\textit{E}xtracting \textit{Da}ta \textit{M}etadata), we combine the calculation of  statistical metrics, data type information, syntactical patterns, and semantic information. By integrating these aspects, we can not only uncover the data characteristics of specific single datasets but also pairwise compare two different datasets. Our tool has a wide variety of applications: the profiles for single datasets can be used for data exploration and to detect hidden patterns in the data.  
 The pairwise data profile comparison can be used in data matching to find similar data 
 and to monitor data changes in data engineering workflows.
\end{abstract}
\maketitle

\section{Introduction}


The need for robust data analysis systems grows with the increasing data volume and the increasing number of available datasets in applications. 
When users receive new datasets that either need to be integrated into an existing database or a data warehouse, or analyzed using ML methods such as classification or clustering, the first step 
is always the same:
\textit{data understanding} and \textit{data exploration}. 
In these tasks, users want a quick overview of how the dataset is structured, 
the characteristics of the data values, and whether there are hidden patterns. In short, users want to find out whether the data is suitable for the intended purpose.

For large datasets, \textit{data profiles} 
are a good way to quickly gain an overview of the most important data characteristics. 
In our tool EDaM, we defined the data profile structure and implemented extraction methods to generate the profiles for given datasets. 

Data profiles should contain \textit{metadata of the entire dataset} as well as a \textit{detailed overview of each column}. In the latter, the following information is stored: 
(1)~the data types, (2)~statistical information, 
(3)~regular expression which describe the data values and (4)~semantic embedding for each column including all its values. 
In the \textit{profiling tool}
EDaM, the metadata and all detailed information for each column from the data are extracted.

There are many applications that need to compare 
the characteristics of datasets; examples include: (1) data science pipelines must evaluate whether the characteristics of the processed data match those of the training data; (2) data integration processes must identify 
joinable columns; (3)
in versioned datasets, 
the significant changes between versions must be identified. 
In all these cases, instead of  comparing (large) datasets, a \textit{comparison of data profiles} can be used. For this, \textit{profile diffs} are calculated in EDaM. 


All profiling methods are already in use in other applications; in EDaM, we offer them all together and \textit{combine data profiles and profile diffs}. In detail, our tool makes the following contributions: \\[0.01cm]
\begin{compactitem}
    \item[C1] Extraction and representation of profiles with data types, statistical and syntactic data properties. 
    \item[C2] Using semantic embeddings for all values of each column.
    \item[C3] Comparison of data profiles based on data types, statistical, syntactic, and semantic data properties; visualization of profile diffs.
    \item[C4] 
    Customization of profiles and profile diffs.
\end{compactitem}

\section{Related Work}

There are several related works that are relevant to this topic.

First, there exist some \textit{data profiling methods} that analyze static data sets.
\citeauthor{Strasser_Hilda} \cite{Strasser_Hilda} defined different statistical metrics for data pipelines,  \citeauthor{DBLP:journals/sigmod/Naumann13} distinguishes basic column statistics from more complex metadata such as dependencies between attributes~\cite{DBLP:journals/sigmod/Naumann13}. \citeauthor{HazarPhD} developed single-column characteristics for tabular data~\cite{HazarPhD} and 
\citeauthor{DBLP:journals/vldb/AbedjanGN15} survey profiling tasks and techniques for relational data, including single-column characteristics
and multi-column dependencies~\cite{DBLP:journals/vldb/AbedjanGN15}. \citeauthor{DBLP:journals/pvldb/PapenbrockBFZN15} presented Meta\-nome as a platform for executing and comparing profiling algorithms, particularly those that discover dependencies such as unique column combinations and functional dependencies~\cite{DBLP:journals/pvldb/PapenbrockBFZN15}.

Closest to our work is the following research field which develops tools for pipelines: 
YData Profiling generates \textit{exploratory reports} with column statistics and visualizations. It also supports comparison reports for multiple datasets, such as training and test data or successive versions, making \textit{differences} visible without inspecting every record~\cite{DBLP:journals/ijon/ClementeRQSPB23}. Capital One DataProfiler provides a \texttt{diff} operation for profiles with the same schema and reports differences in dataset-level and column-level statistics. Its profiles can also contain semantic labels inferred from data values~\cite{CapitalOneDataProfiler}. Related data-discovery systems address a similar matching problem: D3L combines attribute names, value overlap, formats, word embeddings, and numerical distributions to find related tables~\cite{DBLP:conf/icde/BogatuFP020}.

\textit{Semantic column analysis} can produce either an interpretable type label or a continuous representation for similarity search. Sherlock~\cite{DBLP:conf/kdd/HulsebosHBZSKDH19}, developed by ~\citeauthor{DBLP:conf/kdd/HulsebosHBZSKDH19} combines statistical and character-level features with word and paragraph embeddings of column values to predict semantic types, \citeauthor{DBLP:journals/pvldb/ZhangSLHDT20} extend this with Sato semantic type detection by considering table context and dependencies among column labels~\cite{DBLP:journals/pvldb/ZhangSLHDT20}. Starmie learns contextualized column representations and uses them to find unionable tables~\cite{DBLP:journals/pvldb/FanWLZM23}, developed by \citeauthor{DBLP:journals/pvldb/FanWLZM23} 

In our tool, we combine technologies from these three research areas, developing profiles 
and use profiles and semantic embeddings for a pairwise comparison of datasets.

\section{EDaM System Overview}



\begin{figure}
    \centering
\includegraphics[width=0.8\linewidth]{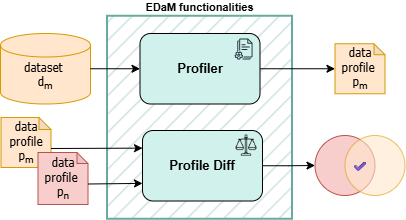}
    \caption{Main Processes of EDaM}
    \label{fig:processes}
\end{figure}

The tool EDaM offers two functionalities, the  \textit{generation of data profiles} for given datasets and the pairwise \textit{comparison of datasets} based on their profiles. 
Figure \ref{fig:processes} provides an overview of EDaM’s two basic functions. In the following, we will explain the individual components of EDaM in detail.


\subsection{Data Profiling}

The data profiles generated in EDaM contain general information of the dataset as well as information of every property. 
In the profiling process, the tool takes a dataset $d$ and generates the corresponding profile $d \rightarrow p$.
The profile contains four different dimensions for each column $c_i$: (1) data types $p_{dt}(c_i)$, (2) statistics $p_{stat}(c_i)$, (3) syntactic information $p_{syn}(c_i)$, and semantic information $p_{sem}(c_i)$. The JSON syntax of such a profile is shown in Listing~\ref{lst:profilestructure}.




\paragraph{Data Type Profiling $p_{dt}(c_i)$}
For each column, the data type 
has to be stored in the profile.  
In the EDaM data profile, we define the data type in two variants. The original data type is derived from the schema and stored as \textit{“init\_type”}. It contains the types: Integer, String, Float, Date, Boolean, and Date-Time. 
In parallel, \textit{featured\_type} is extracted from the data by applying certain heuristics. These heuristics determine the data types for a given dataset (which can be more specific than the \textit{“init\_type”}). 
For example, a column may contain categorical data. To determine this, 
a heuristic is used which calculates the number of unique values and the total number of values. If the quotient is below a specified threshold, we classify the column as categorical.
For the \textit{“featured\_type”}, we define the following feature types: Numeric, Categorical, Text, Date, Array, Object, and Other. 

\paragraph{Statistics Profiling $p_{stat}(c_i)$}
Like other profiling tools, EDaM calculates several statistics for the columns. Table \ref{tab:placeholder}  shows all statistics that are implemented in EDaM. 
Depending on the data type \textit{featured\_type} , it is decided which of the statistics are calculated for a column.
For numerical columns, all relevant statistics are given in Table \ref{tab:placeholder}, Row 1; 
for text and categorical data, only the statistics given in Table \ref{tab:placeholder}, Rows 2 and 3 are meaningful.

\begin{table}[htbp]
    \centering
    \begin{tabularx}{\linewidth}{l | X} 
    \hline
    \textbf{Data type} & \textbf{Statistic} \\ \hline
    Numeric & minimum, maximum, mean, median, mode, standard deviation, median absolute deviation, data range, quartiles, interquartile range, skewness, histogram, outlier count\\
    Text & minimum text length, maximum text length, number of unique values\\
    Categorical & minimum text length, maximum text length, number of unique values\\
    Date time & minimum, maximum, \\ \hline
    \end{tabularx}
    \caption{Description of Data Statistics implemented in EDaM}
    \label{tab:placeholder}
    \vspace{-0.5cm}
\end{table}

\paragraph{Syntax Profiling $p_{syn}(c_i)$}
For syntax profiling, we extract regular expressions from the content of the columns. To extract specific text patterns from the dataset, we use the \verb|grex| Python library \cite{grex_2025} to dynamically build regular expressions based on the values in the input columns. For specific data types like the \texttt{date-time} data type, the predefined data format is used as the syntax pattern.

\paragraph{Semantic Profiling $p_{sem}(c_i)$}
Understanding the semantics of data allows for better processing than relying solely on the syntactic dimension. For this reason, we employ semantic embeddings. The goal is to use existing sentence transformer models to transform the parts of the dataset into vectors in a high-dimensional vector space. 
In the context of tabular data, semantics can be utilized at three different levels: cell, column, and row. In EDaM, we use the semantic embedding at the column level. The column vector representation is calculated as the mean of its cell embeddings. This can be used to compare two columns of the same dataset or to compare columns among different datasets. We use the pretrained sentence transformer model all-MiniLM-L6-v2 \cite{sentencTransformer} for the embedding task.

\paragraph{Data Profile Structure}

The profiles in EDaM are stored as JSON files and have the structure shown in Listing \ref{lst:profilestructure}. For each column of the schema, they contain the 4 profiling dimensions. Metadata about the dataset, such as dataset cardinality, storage usage, and profile creation time, is also part of the data profiles and is shown in the second part of Listing \ref{lst:profilestructure}.\\

\begin{footnotesize}
\begin{lstlisting}[
    float,
    floatplacement=t,
    language=json,
    caption={Profile Structure in EDaM},
    label={lst:profilestructure},
    captionpos=b, 
    frame=single
]
{"PROPERTIES": {
        "column_name": {
            "init_type": "...",
            "featured_type": "...",
            "statistics": {...}, 
            "semantic": {...},
            "syntax": {...}}},
 "GENERAL/META": {
    "num_rows": "...", "num_columns": "...",
    "memory_usage": "...", 
    "exec_time":"...", ...}
}
\end{lstlisting}
\vspace*{-0.5cm}
\end{footnotesize}


\subsection{Comparison of Datasets} 

The second functionality of the tool is the pairwise \textit{comparison of datasets} $d_m, d_n$ based on their profiles $p_m, p_n$. For this, all columns are compared pairwise for the four profile dimensions, and their similarity is calculated. 

\paragraph{Data Type Similarity.} In the current version, we use a simple similarity score calculation for data types and calculate the data type similarity $sim_{dt}({p_m.c_i,p_n.c_j})$ for two columns of different datasets $p_m.c_i, p_n.c_j$ as follows. If the data types are matching then $sim_{dt}({p_m.c_i,p_n.c_j})$ is 1, otherwise 0. For this calculation, we use the \textit{featured\_type} from the profiles to account for edge cases. For example, integer and float types are both classified as numeric feature types; their similarity is 1.

\paragraph{Statistical similarity.} Here, we compare two columns of different  datasets 
based on their statistics stored in the profiles $p_m.c_i, p_n.c_j$. 
For each column, several statistical metrics $m_k$ (like mean, median, std deviation, outlier count, etc.) are  provided. The complete list is shown in Table~\ref{tab:placeholder}. 
We calculate their similarity $sim_{stat}({p_m.c_i,p_n.c_j})$ stepwise as follows:

\begin{enumerate}
    \item for each metric $m_k$ in the statistics, the normalized difference is calculated in the following way:\\
For $m_{ki} = m_k(p_m.c_i)$ and $ m_{kj} = m_k(p_n.c_j)$: 

\[   
sim({m_{ki}, m_{kj}})=
\begin{cases}
\displaystyle \frac{1}{1+|m_{ki}-m_{kj}|}, & \text{if } m_{ki} \text{ and  } m_{kj} \text{ are defined}, \\[3pt]
0, & \text{otherwise.}
\end{cases}
\]

    
\item The statistical similarity of two columns $sim_{stat}({p_m.c_i,p_n.c_j})$ is the average of all metric similarities calculated in (1). 

    
\end{enumerate}

\paragraph{Comparing Syntactic Profiles}
The similarity of the 
regular expressions $sim_{syn}(p_m.c_i, p_n.c_j)$ is determined as follows: Both regexes are converted into finite-state automata (FSA). Their intersection and union are then computed to determine the overlap between the languages they accept. Finally, the Jaccard similarity is calculated as the ratio of the intersection size to the union size, yielding a score between 0 (no overlap) and 1 (identical languages).

\paragraph{Comparing Semantic Profiles}
The semantic profiles in EDaM do not consider schema information (column names, relations between columns, etc.) but use the column content to extract the data's semantic representation. The similarity of the semantic representations of two columns $sim_{sem}({p_m.c_i,p_n.c_j})$ is the cosine similarity of their semantic embeddings (the 384-dimensional vectors).

\paragraph{Comparing Column Pairs and Datasets.}
From two given datasets, we 
calculate 
their similarity based on the generated profiles instead of 
comparing the entire two datasets. 
The similarity of datasets is calculated 
based on the similarity between their columns. 
For each pair of columns, the 4 similarity measures ($dt, stat, syn, sem$) defined above are calculated and their average value is used as an estimation of the \textit{similarity of the column pair}. 



From this value, column pairs with higher similarities (above a certain threshold) are classified as similar using the Hungarian method \cite{hungarian-method}.
An example of the similarity is shown in 
Figure \ref{fig:screenshot3}.

\section{Demonstration Outline \label{sec:demonstration}}

\begin{figure}
    \centering
    \includegraphics[width=0.85\linewidth]{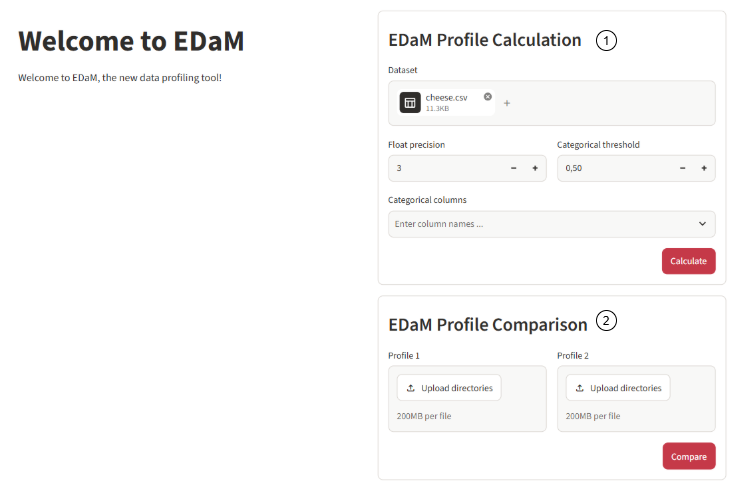}
    \caption{User Interface, Main Page}
      \Description{Description of UImain.png}
    \label{fig:screenshot1}
\end{figure}
\begin{figure}
    \centering
    \includegraphics[width=0.95\linewidth]{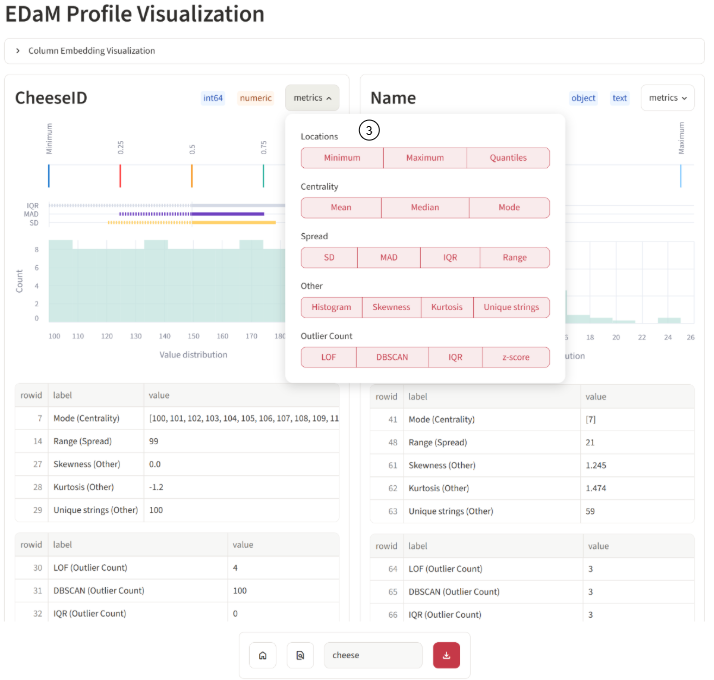}
    \caption{Profile Visualization in the User Interface}
      \Description{Description of }
    \label{fig:screenshot2}
\end{figure}
\begin{figure}
    \centering
    \includegraphics[width=0.95\linewidth]{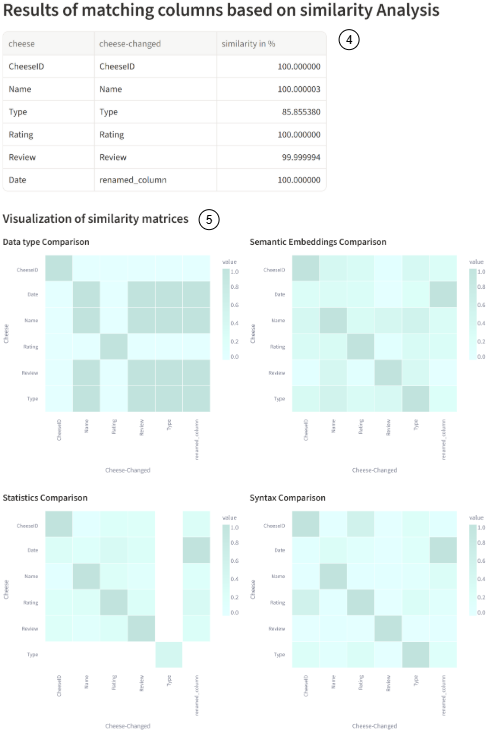}
    \caption{User Interface Profile similarity}
      \Description{Description of }
    \label{fig:screenshot3}
\end{figure}

In this demonstration, we present our tool and its main features: generating and visualizing data profiles for an example dataset, and identifying differences in profiles between data versions or variants. For this demonstration, we use the \textit{cheese} dataset generated by \cite{gouda} (a tool for generating synthetic datasets). The dataset \textit{cheese} contains 6 columns of different data types.

In Figure \ref{fig:screenshot1}, we see the main page of EDaM. Here, users can 
select one of the two EDaM functionalities.  

In the profile calculation \textcircled{\small 1}, users can upload a dataset and set initial configuration parameters, such as the threshold, to define a column as categorical. In the next step, the tool calculates and visualizes the data profile as shown in Figure \ref{fig:screenshot2}. The interactive characteristic of the tool allows users to navigate through the calculated metrics in the profiles. 
Users can then choose which subset of the calculated metrics shall be stored in the JSON profile. In this way, customization is possible
and users can select the relevant and informative metrics 
for their use case \textcircled{\small 3}, Figure~\ref{fig:screenshot2}.
After choosing the desired subset of metrics, the user can save the generated data profile, and the user interface returns the user to the main page. 

With EDaM, we can also compare two datasets. After generating the profiles of both datasets, users can 
upload them in \textcircled{\small 2} in Figure~\ref{fig:screenshot1}. 
In the next step, the tool shows an overview of the similarities of the two datasets' columns as shown in Figure \ref{fig:screenshot3}. In this visualization, the 4 similarity matrices are plotted \textcircled{\small 5}. For this, we calculate the data type similarity ($sim_{dt}$), statistical ($sim_{stat}$), syntactical  ($sim_{syn}$), and semantic similarities ($sim_{sem}$) for each column pair, as before. The UI also shows a table \textcircled{\small 4} of the matched columns using the Hungarian method along with the matching score as shown in Figure \ref{fig:screenshot3} . 

In the demonstration, we will present the tool's functionality with our prepared datasets as shown in this article (profile calculation and profile comparison). 
We also offer users the opportunity 
test the tool for their own applications. 
This feature allows conference attendees to examine their own data with EDaM to uncover hidden  heterogeneity and to identify data quality issues.

The source code and all implementations are available at \\
\href{https://github.com/99lina/EDaM}{https://github.com/99lina/EDaM}.

\section{Conclusion and Future Work} 

The EDaM tool described here can be used as a standalone tool for data exploration and comparison. Its functions can also be used as building blocks in complex data engineering workflows.
In EDaM, the data type profiling, statistics profiling, syntactic and semantic profiling are already available for tabular data. 
The next step is profiles and profile diffs for non-relational data. Whereas for the data type profiling, statistics profiling, and syntactic profiling, the building blocks are already developed, the semantic profiling for these data models is one of the next steps.




\begin{thebibliography}{15}


\ifx \showCODEN    \undefined \def \showCODEN     #1{\unskip}     \fi
\ifx \showISBNx    \undefined \def \showISBNx     #1{\unskip}     \fi
\ifx \showISBNxiii \undefined \def \showISBNxiii  #1{\unskip}     \fi
\ifx \showISSN     \undefined \def \showISSN      #1{\unskip}     \fi
\ifx \showLCCN     \undefined \def \showLCCN      #1{\unskip}     \fi
\ifx \shownote     \undefined \def \shownote      #1{#1}          \fi
\ifx \showarticletitle \undefined \def \showarticletitle #1{#1}   \fi
\ifx \showURL      \undefined \def \showURL       {\relax}        \fi
\providecommand\bibfield[2]{#2}
\providecommand\bibinfo[2]{#2}
\providecommand\natexlab[1]{#1}
\providecommand\showeprint[2][]{arXiv:#2}

\bibitem[Abedjan et~al\mbox{.}(2015)]%
        {DBLP:journals/vldb/AbedjanGN15}
\bibfield{author}{\bibinfo{person}{Ziawasch Abedjan}, \bibinfo{person}{Lukasz Golab}, {and} \bibinfo{person}{Felix Naumann}.} \bibinfo{year}{2015}\natexlab{}.
\newblock \showarticletitle{{Profiling relational data: a survey}}.
\newblock \bibinfo{journal}{\emph{{VLDB} J.}} \bibinfo{volume}{24}, \bibinfo{number}{4} (\bibinfo{year}{2015}), \bibinfo{pages}{557--581}.
\newblock


\bibitem[Bogatu et~al\mbox{.}(2020)]%
        {DBLP:conf/icde/BogatuFP020}
\bibfield{author}{\bibinfo{person}{Alex Bogatu}, \bibinfo{person}{Alvaro A.~A. Fernandes}, \bibinfo{person}{Norman~W. Paton}, {and} \bibinfo{person}{Nikolaos Konstantinou}.} \bibinfo{year}{2020}\natexlab{}.
\newblock \showarticletitle{{Dataset Discovery in Data Lakes}}. In \bibinfo{booktitle}{\emph{{ICDE}}}. \bibinfo{publisher}{{IEEE}}, \bibinfo{pages}{709--720}.
\newblock


\bibitem[{Capital One}(2026)]%
        {CapitalOneDataProfiler}
\bibfield{author}{\bibinfo{person}{{Capital One}}.} \bibinfo{year}{2026}\natexlab{}.
\newblock \bibinfo{title}{{DataProfiler}: Profiler differences}.
\newblock
\urldef\tempurl%
\url{https://github.com/capitalone/DataProfiler#profiler-differences}
\showURL{%
\tempurl}
\newblock
\shownote{Accessed 5 November 2026}.


\bibitem[Clemente et~al\mbox{.}(2023)]%
        {DBLP:journals/ijon/ClementeRQSPB23}
\bibfield{author}{\bibinfo{person}{Fabiana Clemente}, \bibinfo{person}{Gon{\c{c}}alo~Martins Ribeiro}, \bibinfo{person}{Alexandre Quemy}, \bibinfo{person}{Miriam~Seoane Santos}, \bibinfo{person}{Ricardo~Cardoso Pereira}, {and} \bibinfo{person}{Alex Barros}.} \bibinfo{year}{2023}\natexlab{}.
\newblock \showarticletitle{{ydata-profiling: Accelerating data-centric {AI} with high-quality data}}.
\newblock \bibinfo{journal}{\emph{Neurocomputing}}  \bibinfo{volume}{554} (\bibinfo{year}{2023}), \bibinfo{pages}{126585}.
\newblock


\bibitem[Fan et~al\mbox{.}(2023)]%
        {DBLP:journals/pvldb/FanWLZM23}
\bibfield{author}{\bibinfo{person}{Grace Fan}, \bibinfo{person}{Jin Wang}, \bibinfo{person}{Yuliang Li}, \bibinfo{person}{Dan Zhang}, {and} \bibinfo{person}{Ren{\'{e}}e~J. Miller}.} \bibinfo{year}{2023}\natexlab{}.
\newblock \showarticletitle{{Semantics-aware Dataset Discovery from Data Lakes with Contextualized Column-based Representation Learning}}.
\newblock \bibinfo{journal}{\emph{Proc. {VLDB} Endow.}} \bibinfo{volume}{16}, \bibinfo{number}{7} (\bibinfo{year}{2023}), \bibinfo{pages}{1726--1739}.
\newblock


\bibitem[Harmouch(2020)]%
        {HazarPhD}
\bibfield{author}{\bibinfo{person}{Hazar Harmouch}.} \bibinfo{year}{2020}\natexlab{}.
\newblock \emph{\bibinfo{title}{{Single-column data profiling}}}.
\newblock \bibinfo{thesistype}{Ph.\,D. Dissertation}. \bibinfo{school}{University of Potsdam, Germany}.
\newblock
\urldef\tempurl%
\url{https://publishup.uni-potsdam.de/frontdoor/index/index/docId/47455}
\showURL{%
\tempurl}


\bibitem[Hulsebos et~al\mbox{.}(2019)]%
        {DBLP:conf/kdd/HulsebosHBZSKDH19}
\bibfield{author}{\bibinfo{person}{Madelon Hulsebos}, \bibinfo{person}{Kevin~Zeng Hu}, \bibinfo{person}{Michiel~A. Bakker}, \bibinfo{person}{Emanuel Zgraggen}, \bibinfo{person}{Arvind Satyanarayan}, \bibinfo{person}{Tim Kraska}, \bibinfo{person}{{\c{C}}agatay Demiralp}, {and} \bibinfo{person}{C{\'{e}}sar~A. Hidalgo}.} \bibinfo{year}{2019}\natexlab{}.
\newblock \showarticletitle{{Sherlock: {A} Deep Learning Approach to Semantic Data Type Detection}}. In \bibinfo{booktitle}{\emph{{KDD}}}. \bibinfo{publisher}{{ACM}}, \bibinfo{pages}{1500--1508}.
\newblock


\bibitem[Kuhn(1955)]%
        {hungarian-method}
\bibfield{author}{\bibinfo{person}{Harold~W. Kuhn}.} \bibinfo{year}{1955}\natexlab{}.
\newblock \showarticletitle{The Hungarian method for the assignment problem}.
\newblock \bibinfo{journal}{\emph{Naval Research Logistics (NRL)}}  \bibinfo{volume}{52} (\bibinfo{year}{1955}).
\newblock
\urldef\tempurl%
\url{https://api.semanticscholar.org/CorpusID:9426884}
\showURL{%
\tempurl}


\bibitem[Naumann(2013)]%
        {DBLP:journals/sigmod/Naumann13}
\bibfield{author}{\bibinfo{person}{Felix Naumann}.} \bibinfo{year}{2013}\natexlab{}.
\newblock \showarticletitle{{Data profiling revisited}}.
\newblock \bibinfo{journal}{\emph{{SIGMOD} Rec.}} \bibinfo{volume}{42}, \bibinfo{number}{4} (\bibinfo{year}{2013}), \bibinfo{pages}{40--49}.
\newblock


\bibitem[Papenbrock et~al\mbox{.}(2015)]%
        {DBLP:journals/pvldb/PapenbrockBFZN15}
\bibfield{author}{\bibinfo{person}{Thorsten Papenbrock}, \bibinfo{person}{Tanja Bergmann}, \bibinfo{person}{Moritz Finke}, \bibinfo{person}{Jakob Zwiener}, {and} \bibinfo{person}{Felix Naumann}.} \bibinfo{year}{2015}\natexlab{}.
\newblock \showarticletitle{{Data Profiling with Metanome}}.
\newblock \bibinfo{journal}{\emph{Proc. {VLDB} Endow.}} \bibinfo{volume}{8}, \bibinfo{number}{12} (\bibinfo{year}{2015}), \bibinfo{pages}{1860--1863}.
\newblock


\bibitem[Restat et~al\mbox{.}(2022)]%
        {gouda}
\bibfield{author}{\bibinfo{person}{Valerie Restat}, \bibinfo{person}{Gerrit Boerner}, \bibinfo{person}{Andr{\'{e}} Conrad}, {and} \bibinfo{person}{Uta St{\"{o}}rl}.} \bibinfo{year}{2022}\natexlab{}.
\newblock \showarticletitle{{GouDa - generation of universal data sets: improving analysis and evaluation of data preparation pipelines}}. In \bibinfo{booktitle}{\emph{DEEM@SIGMOD}}. \bibinfo{publisher}{{ACM}}, \bibinfo{pages}{2:1--2:6}.
\newblock


\bibitem[Stahl(2025)]%
        {grex_2025}
\bibfield{author}{\bibinfo{person}{Peter~M. Stahl}.} \bibinfo{year}{2025}\natexlab{}.
\newblock \bibinfo{title}{grex: A command-line tool and Rust library with Python bindings for generating regular expressions from user-provided test cases}.
\newblock \bibinfo{howpublished}{\url{https://pypi.org/project/grex/}}.
\newblock
\urldef\tempurl%
\url{https://github.com/pemistahl/grex}
\showURL{%
\tempurl}
\newblock
\shownote{Version 1.0.2}.


\bibitem[Strasser and Klettke(2024)]%
        {Strasser_Hilda}
\bibfield{author}{\bibinfo{person}{Sebastian Strasser} {and} \bibinfo{person}{Meike Klettke}.} \bibinfo{year}{2024}\natexlab{}.
\newblock \showarticletitle{Transparent Data Preprocessing for Machine Learning}. In \bibinfo{booktitle}{\emph{HILDA@SIGMOD}}. \bibinfo{publisher}{{ACM}}, \bibinfo{pages}{1--6}.
\newblock


\bibitem[Wang et~al\mbox{.}(2020)]%
        {sentencTransformer}
\bibfield{author}{\bibinfo{person}{Wenhui Wang}, \bibinfo{person}{Furu Wei}, \bibinfo{person}{Li Dong}, \bibinfo{person}{Hangbo Bao}, \bibinfo{person}{Nan Yang}, {and} \bibinfo{person}{Ming Zhou}.} \bibinfo{year}{2020}\natexlab{}.
\newblock \showarticletitle{{MiniLM: Deep Self-Attention Distillation for Task-Agnostic Compression of Pre-Trained Transformers}}. In \bibinfo{booktitle}{\emph{NeurIPS}}.
\newblock


\bibitem[Zhang et~al\mbox{.}(2020)]%
        {DBLP:journals/pvldb/ZhangSLHDT20}
\bibfield{author}{\bibinfo{person}{Dan Zhang}, \bibinfo{person}{Yoshihiko Suhara}, \bibinfo{person}{Jinfeng Li}, \bibinfo{person}{Madelon Hulsebos}, \bibinfo{person}{{\c{C}}agatay Demiralp}, {and} \bibinfo{person}{Wang{-}Chiew Tan}.} \bibinfo{year}{2020}\natexlab{}.
\newblock \showarticletitle{{Sato: Contextual Semantic Type Detection in Tables}}.
\newblock \bibinfo{journal}{\emph{Proc. {VLDB} Endow.}} \bibinfo{volume}{13}, \bibinfo{number}{11} (\bibinfo{year}{2020}), \bibinfo{pages}{1835--1848}.
\newblock


\end{thebibliography}
\end{document}